\documentclass[pdflatex,sn-nature]{sn-jnl}

\usepackage{graphicx}
\usepackage{amsmath,amssymb,amsfonts}
\usepackage{booktabs}
\usepackage{xcolor}
\usepackage{subfiles}

\newcommand{\rifit}{Rifit}

\newcommand{\edit}[1]{#1}

\makeatletter
\def\toclevel@paragraph{3}
\makeatother

\begin{document}

\title{Deep generative modeling of protein–ligand induced fit with Riemannian diffusion bridges}

\author[1]{\fnm{Hyeongwoo} \sur{Kim}}
\author[1]{\fnm{Seokhyun} \sur{Moon}}
\author*[1,2,3,4,5]{\fnm{Woo Youn} \sur{Kim}}\email{wooyoun@kaist.ac.kr}

\affil[1]{\orgdiv{Department of Chemistry}, \orgname{Korea Advanced Institute of Science and Technology (KAIST)}, \orgaddress{\city{Daejeon}, \postcode{34141}, \country{Republic of Korea}}}
\affil[2]{\orgdiv{Kim Jaechul Graduate School of AI}, \orgname{Korea Advanced Institute of Science and Technology (KAIST)}, \orgaddress{\city{Seoul}, \country{Republic of Korea}}}
\affil[3]{\orgdiv{Department of AX}, \orgname{Korea Advanced Institute of Science and Technology (KAIST)}, \orgaddress{\city{Daejeon}, \country{Republic of Korea}}}
\affil[4]{\orgname{HITS Inc.}, \orgaddress{\city{Seoul}, \postcode{06241}, \country{Republic of Korea}}}
\affil[5]{\orgdiv{InnoCORE AI-CRED Institute}, \orgname{Korea Advanced Institute of Science and Technology (KAIST)}, \orgaddress{\city{Daejeon}, \postcode{34141}, \country{Republic of Korea}}}

\abstract{{Predicting how a ligand binds to a protein requires locating the binding site and accommodating conformational changes in both molecules. Here we introduce Rifit, a generative model of protein--ligand induced fit that predicts the bound complex from the structures of the individual partners without prior knowledge of the binding site. Rifit learns interactions between ligand atoms and residues across the protein and reuses them as a Riemannian diffusion bridge adjusts both molecules. We trained the model on diverse starting conformations generated by perturbing unbound receptors with RieProDy, our structure-preserving unbound protein data augmentation algorithm. On two retrospective benchmarks, the top-ranked pose preserved ligand chemical identity and fell within 2~\AA{} of the experimental pose for 53.6\% of complexes in PoseBusters and 50.5\% of complexes in our single-chain, single-ligand subset of Runs N' Poses, averaged across repeats. On the 53 single-chain PoseBusters complexes, joint success rates were similar for Rifit (71.7\%) and AlphaFold~3 (69.8\%). Reducing refinement from 20 to eight steps lowered mean GPU time per PoseBusters target from 1.68 to 1.03~s in batches, with a 2.3 percentage point decrease in success. Against a single KRAS G12D structure, Rifit processed 1.95 million ligands at 0.523~GPU seconds per completed ligand.}}

\maketitle

\section{Introduction}
\label{introduction}

Accurate prediction of protein--ligand complex structures is essential for understanding the molecular mechanisms of cellular signaling and drug action~\cite{rasmussen2011beta2gs,schindler2000sti571}.
Complex formation involves an interplay between the structural properties of the binding partners, their conformational flexibility, and intermolecular interactions~\cite{teague2003flexibility}.
Upon association, these interactions can stabilize conformations distinct from those of the unbound molecules~\cite{gutteridge2005conformational,clark2019flexibility}.
The challenge in modeling induced fit is that the shape of the binding site constrains the ligand pose, while contacts with the ligand can in turn reshape the site~\cite{koshland1958specificity,sherman2006induced}.

In recent years, all-atom co-folding models have emerged that jointly predict the structures of proteins, nucleic acids and small molecules within a complex~\cite{krishna2024allatom,boitreaud2024chai}.
AlphaFold~3~\cite{abramson2024alphafold3}, Boltz~\cite{wohlwend2025boltz, passaro2025boltz2}, and Protenix~\cite{bytedance2025protenix} use evolutionary information from multiple sequence alignments (MSAs) to achieve high accuracy.
Even with precomputed MSAs, these models require computationally expensive triangular updates to infer the geometry of the entire complex~\cite{jumper2021alphafold2,wu2025flashbias}.
This geometric information guides the generation of all atomic coordinates from Gaussian noise, a process that can take hundreds of diffusion steps~\cite{abramson2024alphafold3}.

More recently, ESMFold2~\cite{candido2026esmfold2} and K-Fold~\cite{bae2026kfold} have enabled complex structure prediction without an MSA search.
Both use representations from large-scale protein language models pretrained on vast collections of sequences~\cite{rives2021biological,lin2023evolutionary}.
K-Fold, in particular, uses a diffusion bridge to transform the unbound structures of the individual partners into a bound complex.
For all-atom structure prediction, K-Fold adds noise independently to each atom along the bridge, so the model may need to reconstruct even regions that change little upon binding.

Given the unbound structures, can we accurately predict the complex by modeling only what changes upon binding?
Classical docking often assumes that the receptor conformation changes little from one ligand to another~\cite{lexa2012receptor}.
Under this approximation, AutoDock Vina~\cite{trott2010vina} and smina~\cite{koes2013smina} hold the receptor fixed and search only over ligand poses and internal conformations.
This reduction in degrees of freedom makes it computationally efficient to screen many ligands against the same target~\cite{forli2016autodock,lyu2019ultralarge}.
\mbox{DiffDock}~\cite{corso2022diffdock} uses the same reduced search space to generate ligand poses by diffusion on a product manifold of translations, rotations and torsions.
A rigid pocket, however, can exclude the correct pose when nearby residues must move to accommodate the ligand~\cite{mcgovern2003decay,sherman2006induced}.
To account for such rearrangements, DynamicBind~\cite{lu2024dynamicbind}, NeuralPLexer~\cite{qiao2024neuralplexer} and FlowDock~\cite{morehead2025flowdock} jointly predict the ligand pose and receptor conformation.
Despite these advances, substantial gaps in docking accuracy and structural validity persist between flexible docking methods and leading co-folding models~\cite{ma2024posebench,morehead2025flowdock}.
Achieving comparable accuracy while retaining the computational efficiency of molecular docking remains an outstanding challenge.

\edit{Here, we introduce Rifit, a generative model of protein--ligand induced fit. Given the unbound structures, Rifit uses a Riemannian diffusion bridge~\cite{jo2023mixture-of-riemannian-diffusion-processes} to predict the ligand pose together with changes in protein conformation. The bridge acts on a product manifold of translations, rotations and torsion angles, preserving local geometric constraints from the input structures.}
To train Rifit to recover a bound complex from a range of unbound-state conformations, we introduce RieProDy, a data augmentation method that perturbs the internal coordinates of the unbound receptor to be used as an initial conformation for the bridge process.
We designed Rifit's architecture around E2Former~\cite{li2025e2former}, an equivariant transformer that reduces the cost of tensor products while increasing their expressive power.
A shared pair representation encodes potential interactions between every ligand atom and every receptor residue regardless of the initial ligand placement.

\edit{We compare Rifit with docking and co-folding methods on the PoseBusters subset of PoseBench~\cite{ma2024posebench,buttenschoen2024posebusters} and on 668 complexes selected from Runs N' Poses~\cite{skrinjar2026rnp} (RNP). Each selected RNP complex contains a single protein chain and a single ligand.} \edit{We measure how often the top-ranked prediction recovers the experimental ligand pose while preserving chemical identity. We then examine how the number of refinement steps affects accuracy and computational cost.}
\edit{On PoseBusters,} Rifit performs comparably to the co-folding models in recovering accurate ligand poses that preserve chemical identity.
Compared with AlphaFold~3 and K-Fold, Rifit substantially reduces both the training cost and the measured GPU time per target at inference.

\section{Results}

\subsection{Modeling protein--ligand induced fit with a Riemannian diffusion bridge}
\label{sec:overview}

\begin{figure}[!htbp]
\centering
\includegraphics[width=\linewidth,height=0.65\textheight,keepaspectratio]{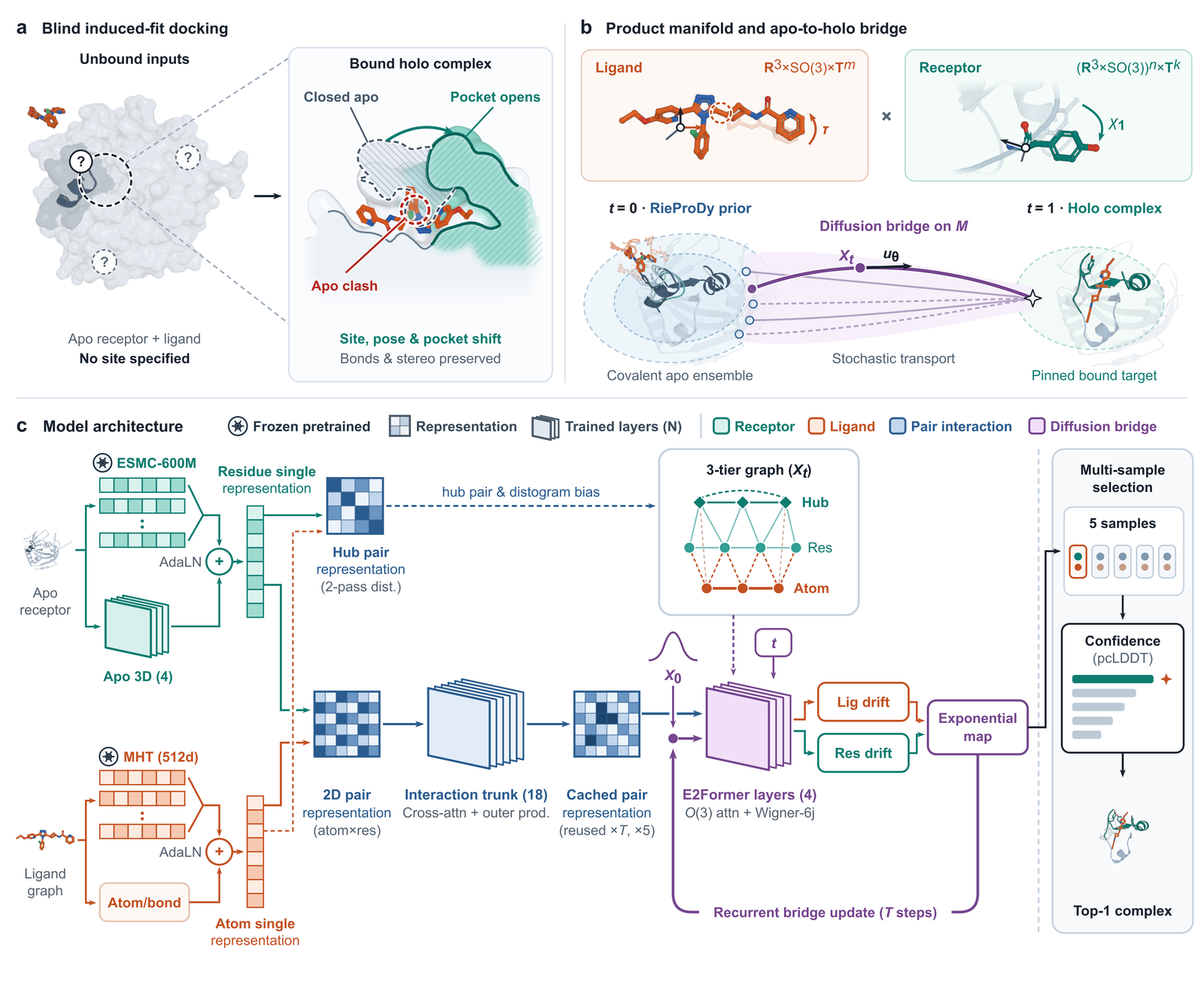}
\caption{\textbf{Rifit models protein--ligand induced fit with a Riemannian diffusion bridge.} \textbf{a}, Given an unbound receptor and a ligand conformer, Rifit predicts the binding site, ligand pose and receptor conformation jointly. The schematic illustrates how a pocket can open to accommodate a ligand that would clash with the unbound receptor. \textbf{b}, The bridge couples ligand translation, rotation and $m$ torsions to the motions of $n$ residue frames and $k$ side-chain torsions. During training, RieProDy perturbs the unbound receptor to generate alternative starting structures at $t=0$ for the same experimental complex at $t=1$. \textbf{c}, Pretrained protein and ligand encoders supply features for an 18-block interaction network. Rifit computes a representation for each ligand atom--residue pair once and reuses it across all $T$ updates and five candidates. At each step, four E2Former layers combine these features with the current geometry of ligand atoms, receptor residues and hubs to predict how both molecules move. Rifit ranks the resulting complexes by predicted confidence (pcLDDT).}
\label{fig:rifitoverview}
\end{figure}

\edit{Given a receptor structure and a ligand conformer, \rifit{} predicts the ligand pose and the accompanying changes in receptor conformation (Fig.~\ref{fig:rifitoverview}a,b).
Without a predefined binding site, the ligand may initially lie far from the residues it will contact.
We therefore infer potential interactions across the entire receptor independently of the initial ligand placement.}

\edit{For each residue, we combine a sequence embedding from the pretrained protein language model ESM~C~\cite{candido2026esmfold2} with a geometric encoding of its three-dimensional neighborhood in the input structure.
For each ligand atom, we combine chemical features with an embedding from the pretrained molecular heat transformer~\cite{qiao2024neuralplexer}, which encodes the ligand graph.
Across 18 interaction blocks, attention within each molecule and bidirectional cross-attention between them update these embeddings. Gated updates build a shared representation for each ligand atom and receptor residue. We compute this interaction map once per input pair and reuse it for every candidate and every step of the diffusion bridge (Fig.~\ref{fig:rifitoverview}c).}

\edit{As the molecules move, we recompute the geometry of local contacts.
We represent each residue by one node and derive individual atomic positions from its current backbone frame and side-chain angles.
A single edge can thus encode distances and directions from a ligand atom to several protein atoms.
At each bridge step, an E2Former-based equivariant attention network~\cite{li2025e2former} combines this geometry with the fixed interaction map and the bridge time.
For long-range communication through receptor hubs, it shares tensor product computations across edges incident on the same node.
The predicted drift jointly updates the ligand pose and internal conformation, the protein backbone and the side chains on a product manifold of translations, rotations and torsions.
To orient the ligand within a pocket, the network also predicts a local correction to its rotation. The correction depends on the directions of nearby residues relative to each ligand atom and on the corresponding entries in the interaction map. We rank the resulting complexes by predicted confidence.}

\subsection[Recovery of ligand poses and chemical identity]{\edit{Recovery of ligand poses and chemical identity}}
\label{sec:posebench}
\begin{figure}[!htbp]
\centering
\includegraphics[width=\linewidth,height=0.67\textheight,keepaspectratio]{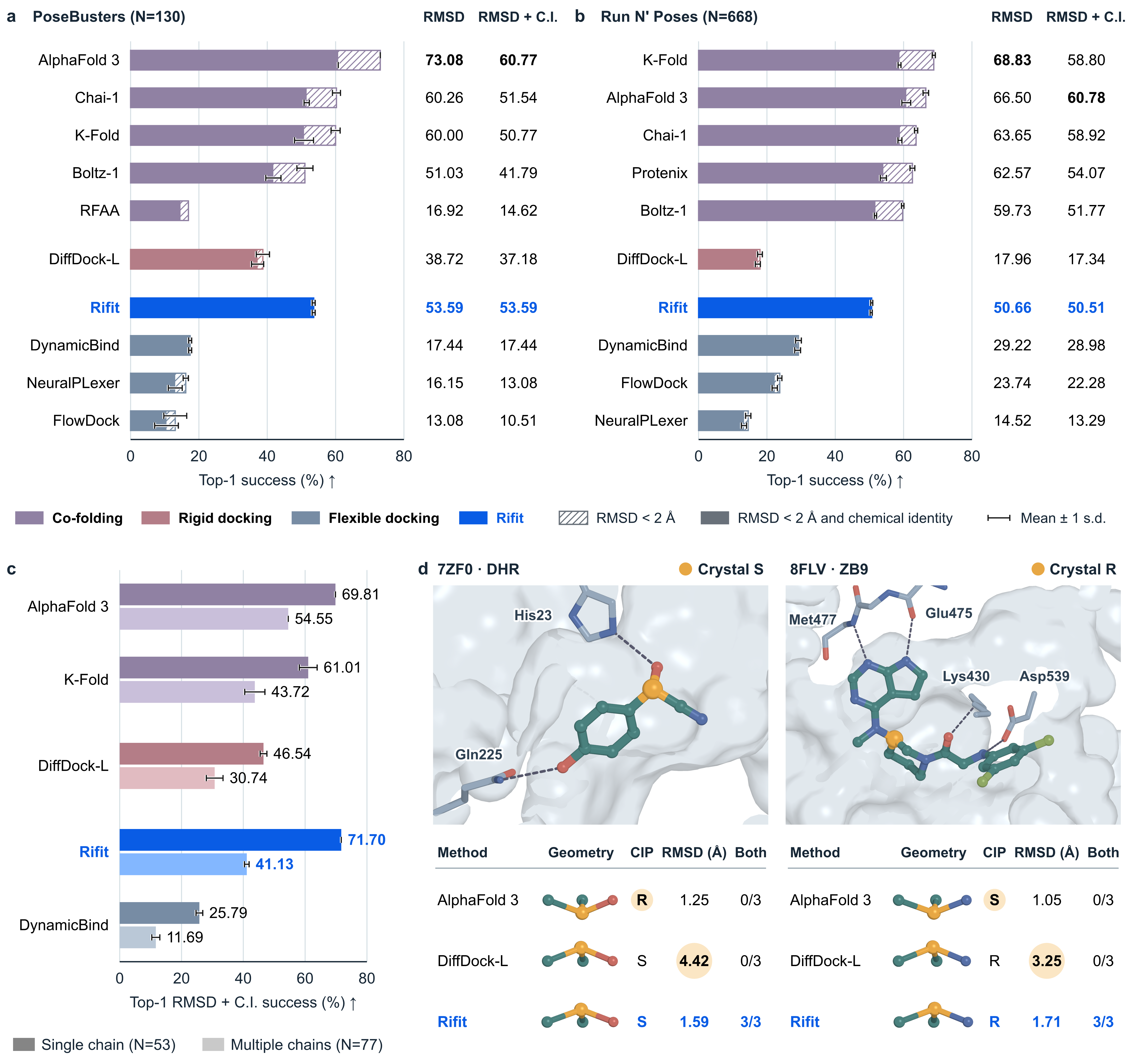}
\caption{{\textbf{Top-ranked ligand pose recovery and chemical identity.} \textbf{a,b}, PoseBusters and RNP. Full bars show the fraction of top-ranked poses with ligand RMSD below 2~\AA{}. Solid fills additionally require correct chemical identity in the same pose. Rows show co-folding, rigid docking and flexible docking methods, in that order. DiffDock-L uses a rigid receptor. Rifit is highlighted in blue among flexible docking methods. For each criterion, bold values mark the highest success rate among co-folding methods and the highest across all docking methods combined. \textbf{c}, Joint success for single-chain ($n=53$) and multichain ($n=77$) receptors in PoseBusters. Bars and whiskers in \textbf{a--c} show means and one sample standard deviation across repeats. Rifit ranked five candidates per seed by pcLDDT after 20 refinement steps, with three seeds for PoseBusters and five for RNP. \textbf{d}, Crystal binding pockets and local stereochemistry for 7ZF0 and 8FLV. Gold marks the stereocentre. Dashed lines indicate N/O contacts within 3.2~\AA{}. Pale yellow marks inverted stereochemistry or RMSD of at least 2~\AA{} in all three repeats.}}
\label{fig:repeatdocking}
\end{figure}

\edit{We assessed how accurately Rifit recovered experimental ligand poses on PoseBusters and RNP without prior knowledge of the binding site. For each system and seed, we selected the highest-confidence of five candidates after 20 refinement steps. We first measured the fraction of top-ranked ligands with a heavy-atom root-mean-square deviation (RMSD) below 2~\AA{}. We then asked how often that same pose also preserved the chemical identity of the input ligand (Fig.~\ref{fig:repeatdocking}a,b).}

\edit{In multichain assemblies, the same ligand can occupy equivalent sites on different copies of a protein. We therefore evaluated all methods against a common set of reference-supported sites. With the first public predictions held fixed, revising site correspondence and receptor alignment increased pose recovery from 70 to 95 of 130 systems for AlphaFold~3 and from 47 to 78 for Chai-1 (Supplementary Section~S11).}

\edit{On PoseBusters, Rifit recovered 53.59\% of poses, all of which passed the chemical identity check. With both criteria applied, DiffDock-L reached 37.18\%, the highest rate among the other docking methods. Among co-folding models, Boltz-1, K-Fold, Chai-1 and AlphaFold~3 reached 41.79\%, 50.77\%, 51.54\% and 60.77\%, respectively. The choice of endpoint affected the comparison. For example, AlphaFold~3 recovered 73.08\% of poses by RMSD alone. A ligand can lie close to the reference while differing at a stereocentre, as illustrated by the local geometries in Fig.~\ref{fig:repeatdocking}d.}

\edit{The comparison with AlphaFold~3 differed by receptor composition (Fig.~\ref{fig:repeatdocking}c). On the 53 single-chain PoseBusters systems, 71.70\% of Rifit predictions and 69.81\% of AlphaFold~3 predictions met both criteria. On the 77 multichain systems, the corresponding rates were 41.13\% and 54.55\%.}

\edit{The high recovery on single-chain PoseBusters systems did not extend to all single-chain complexes. On RNP, Rifit recovered 50.66\% of poses by RMSD alone and 50.51\% under both criteria. The latter rate exceeded that of DynamicBind (28.98\%), the strongest docking baseline on this panel, and fell below those of the co-folding models, which ranged from 51.77\% for Boltz-1 to 60.78\% for AlphaFold~3.}

\subsection{Accuracy and computational cost of few-step docking}
\label{sec:efficiency}
\begin{figure}[!htbp]
\centering
\makebox[\linewidth][c]{\begin{minipage}{147mm}
\centering
\includegraphics[width=\linewidth]{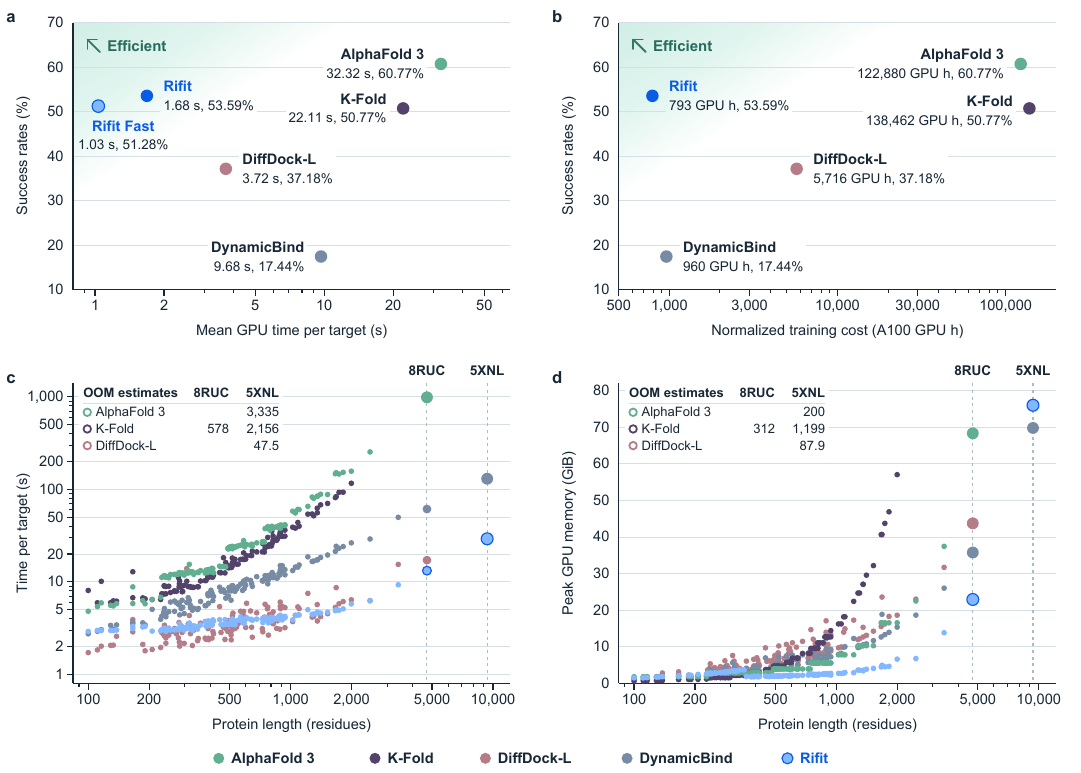}
\caption{{\textbf{Computational cost and pose recovery.} \textbf{a}, Mean GPU time per completed target and top-1 success on PoseBusters. Success required ligand RMSD below 2~\AA{} and correct chemical identity in the same pose. Rates average three repeats, counting missing predictions as failures. Separate GH200 timing runs generated five candidates per target. Rifit Fast and Rifit used 8 and 20 steps, respectively, with up to 32 targets per batch and graph preparation excluded. Other methods processed one target at a time. K-Fold timings include AtlasFold. AlphaFold~3 timings exclude JAX compilation. Model loading and MSA searches were excluded. \textbf{b}, Estimated training cost normalized to A100 GPU hours using peak arithmetic throughput. Both Rifit samplers share one checkpoint. Shading in \textbf{a,b} indicates higher success at lower cost. \textbf{c,d}, Time and peak GPU memory per target at batch size one. Rifit used eight steps. For AlphaFold~3 on 8RUC, we estimated the run time of 988.76~s and peak memory of 68.34~GiB because verified measurements were unavailable. Insets show estimates for runs that exhausted GPU memory. We extrapolated from quadratic fits to completed runs using padded token counts for co-folding models and residue counts for DiffDock-L. For K-Fold, memory excludes 14.83~GiB of resident model allocations. Other methods show full allocator peaks. Estimates alone cannot establish GPU memory requirements.}}
\label{fig:rifitcost}
\end{minipage}}
\end{figure}

\edit{Because Rifit computes the interaction map only once, we could vary the number of structural updates without repeating the initial encoding. With the same weights and five candidates per target, reducing refinement from 20 steps to eight lowered mean GPU time from 1.68 to 1.03~s per PoseBusters target. Top-1 success under both criteria decreased from 53.59\% to 51.28\% (Fig.~\ref{fig:rifitcost}a).}

\edit{K-Fold and AlphaFold~3 averaged 22.11 and 32.32~s per completed target, respectively. Rifit processed up to 32 targets per batch, whereas the other methods processed one at a time. These measurements therefore compare throughput under the tested configurations. Both Rifit settings share the training cost shown in Fig.~\ref{fig:rifitcost}b. We estimated this cost from the time per training update and normalized across devices using peak arithmetic throughput.}

\edit{We also measured how inference time and memory use varied with protein length at a batch size of one (Fig.~\ref{fig:rifitcost}c,d). For the 9,364-residue assembly 5XNL, the eight-step sampler generated and ranked five candidates in 29.22~s, with a peak GPU allocation of 76.01~GiB.}

\newpage
\subsection[Training and sampling ablations]{\edit{Training and sampling ablations}}
\label{sec:rifitablations}
\begin{figure}[!htbp]
\centering
\makebox[\linewidth][c]{\begin{minipage}{147mm}
\centering
\includegraphics[width=\linewidth]{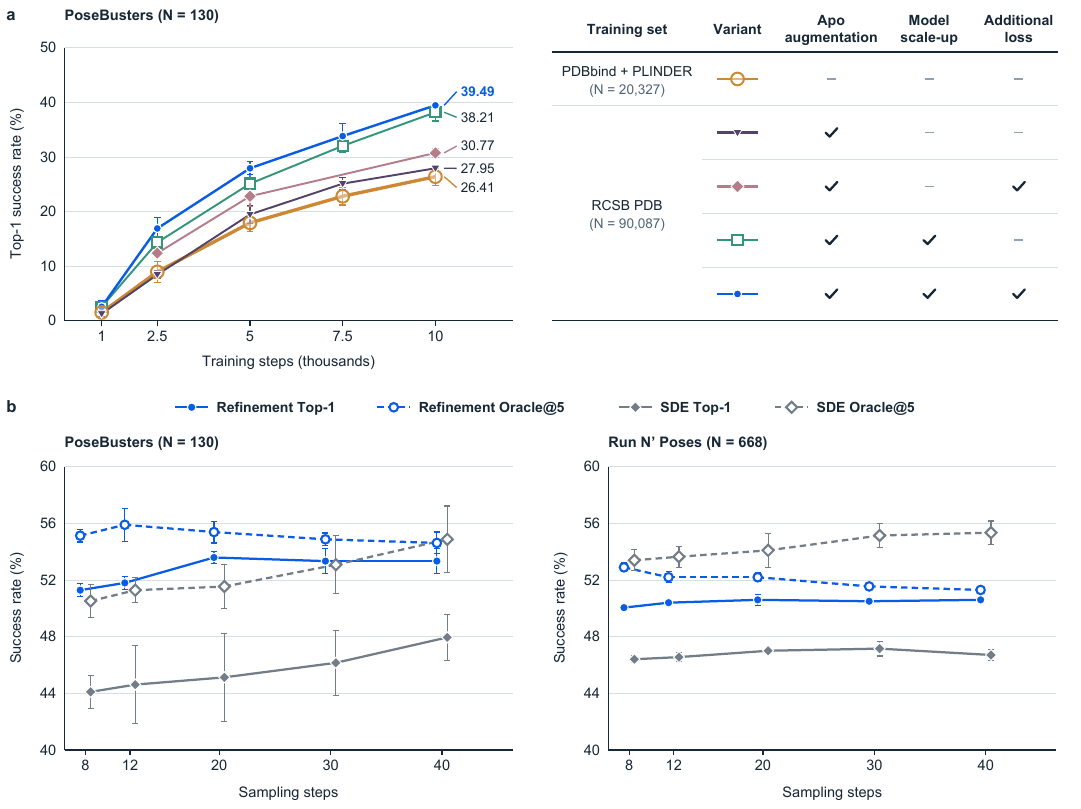}
\caption{{\textbf{Effects of training choices and ligand sampling on pose recovery.} \textbf{a}, Top-1 success on PoseBusters during Stage~1 with eight refinement steps at inference. The table identifies the five variants. Training set sizes count distinct eligible PDB entries. The first variant uses entries with a primary ligand annotated by PDBbind or PLINDER. The full filtered RCSB PDB set includes this subset. Apo augmentation perturbs the unbound receptor. Model scale-up adds 18 interaction blocks. The additional loss combines pose mean squared error and a smooth local distance difference test term. Labels report success at 10,000 updates. \textbf{b}, Success on PoseBusters and RNP after 35,000 training updates. Refinement uses deterministic updates. Stochastic differential equation (SDE) sampling ends with a noise-free update. Receptor updates are deterministic in both cases. Solid lines show the highest-confidence pose (Top-1), and dashed lines show success for any of five candidates per seed (Oracle@5). In both panels, success requires ligand RMSD below 2~\AA{}. Missing predictions count as failures. Points and error bars show means and one sample standard deviation across three inference seeds, except for the 2,500-update result with apo augmentation and additional loss but no model scale-up. Only an author-reported aggregate (12.4\%) was available for this point, so no error bar is shown.}}
\label{fig:rifitablations}
\end{minipage}}
\end{figure}

\edit{We measured pose recovery by RMSD alone to compare five training configurations at matched points during Stage~1, using eight refinement steps for inference (Fig.~\ref{fig:rifitablations}a). At 10,000 updates, expanding the training set from 20,327 to 90,087 entries and introducing RieProDy together increased top-1 pose recovery on PoseBusters from 26.41\% to 27.95\%. On the expanded training set with RieProDy, scaling up the interaction network increased recovery from 27.95\% to 38.21\% without the additional loss and from 30.77\% to 39.49\% with it. The corresponding gains from the additional loss were 2.82 and 1.28 percentage points for the smaller and larger networks, respectively.}

\edit{We then held the final Stage~2 weights fixed and varied the number of ligand sampling steps (Fig.~\ref{fig:rifitablations}b). On RNP, increasing stochastic sampling from 8 to 40 steps raised the fraction of targets with at least one accurate pose among five candidates from 53.39\% to 55.34\%. Top-1 recovery changed little, from 46.41\% to 46.71\%. With eight deterministic refinement steps, top-1 recovery was 50.05\%.}

\newpage
\subsection[Docking throughput at library scale]{\edit{Docking throughput at library scale}}
\label{sec:rifitthroughput}
\begin{figure}[!htbp]
\centering
\makebox[\linewidth][c]{\begin{minipage}{147mm}
\centering
\includegraphics[width=\linewidth]{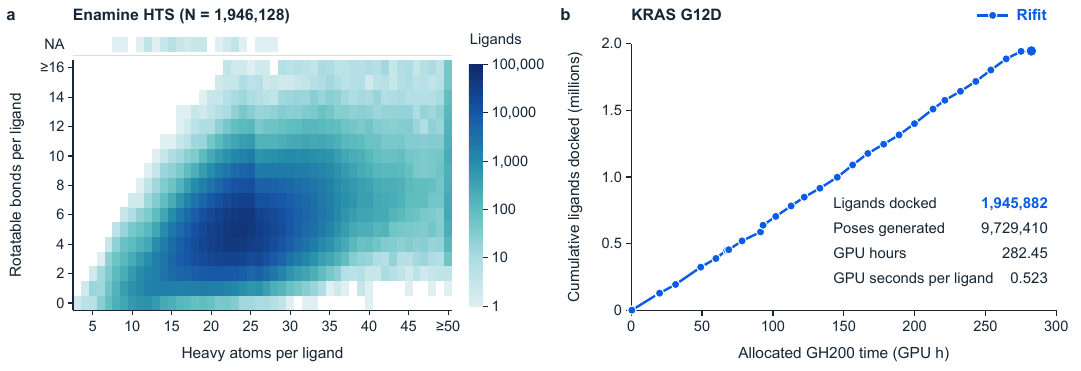}
\caption{{\textbf{Rifit docking throughput for the Enamine HTS collection against KRAS G12D.} \textbf{a}, Distribution of 1,946,128 catalogue entries by vendor-reported heavy atom and rotatable bond counts. Colour indicates the number of entries on a logarithmic scale. White cells are empty. The last column and uppermost numeric row pool counts of at least 50 heavy atoms and at least 16 rotatable bonds, respectively. NA indicates 39 entries without a reported rotatable bond count. \textbf{b}, Cumulative number of ligands with an archived pose as a function of allocated GH200 GPU time. Lines connect progress records in chronological order. After 67 input exclusions and 179 ligand preparation failures, Rifit generated five poses for each of 1,945,882 ligands. We retained the highest-confidence complex and all five scores per ligand. The 282.45~GPU hours include interruptions and recovery and exclude receptor preparation and batch-size tests.}}
\label{fig:rifitthroughput}
\end{minipage}}
\end{figure}

\edit{To measure throughput when many ligands share a target, we docked the Enamine HTS collection against a single predicted unbound structure of KRAS G12D (Fig.~\ref{fig:rifitthroughput}). Using eight refinement steps, Rifit generated 9,729,410 candidate poses for 1,945,882 of the 1,946,128 catalogue entries. The calculation used 282.45~GH200 GPU hours, or 0.523~GPU seconds per completed ligand, including interrupted runs and recovery. At the observed throughput per GPU, 12 GH200 GPUs could complete the screen in 23.5~h. For the same workload on 12 GPUs, we estimate 41.5 days for K-Fold and 60.7 days for AlphaFold~3 from their mean single-complex timings on PoseBusters (Fig.~\ref{fig:rifitcost}a). These estimates imply that batched Rifit inference would be 42 and 62 times faster, respectively.}

\section{Discussion}
\label{sec:discussion}
\edit{A ligand can start far from its binding site, where local contacts provide little guidance about its eventual pose. Rifit addresses this problem by learning interactions across the entire receptor before the first structural update. In the training comparisons, adding 18 interaction blocks produced the largest gain in pose recovery at 10,000 updates, both with and without the additional loss. The comparison supports investing computation in an interaction map that the model can reuse throughout generation. The effects of expanding the training set and perturbing the unbound receptor remain difficult to separate because we introduced both changes together.}

\edit{Rifit narrowed the gap between docking and co-folding on PoseBusters, particularly for single-chain receptors. Its lower recovery on RNP shows that chain count alone cannot explain the difference between panels. Chemical identity also affected comparisons across methods. This check detects changes such as stereochemical inversions, but a pose that passes can still contain clashes or adopt a strained conformation. Both panels informed model development, so evaluation on independent complexes will be important for assessing generalization.}

\edit{With eight refinement steps, Rifit traded 2.31 percentage points of joint success on PoseBusters for a 39\% reduction in GPU time per target. The throughput achieved for KRAS G12D illustrates the practical benefit of batching many ligands against one receptor. Whether this translates into improved retrieval of active compounds depends on how the predicted complexes are scored and requires a separate enrichment study.}

\edit{Rifit allows the protein backbone and side chains to move as the ligand pose changes. An accurate ligand pose alone does not establish how closely the predicted pocket resembles the bound structure.}

\begingroup

\section{Methods}
\label{sec:methods}
\subsection{Molecular representation and configuration space}
\label{sec:representations-and-notations}
Given a receptor structure and a three-dimensional ligand conformer, Rifit predicts the location of the binding site, the pose of the ligand and the conformation of the receptor in the complex. The input contains no designated pocket. We distinguish the coordinates used to describe intermolecular contacts from the variables that the model updates during docking. For example, a single change in a side-chain dihedral can displace several atoms at the protein--ligand interface. We represent this motion by one angle and use the resulting atomic positions to describe the new contact geometry.

For a ligand with $m$ rotatable bonds, we specify a position, an orientation and $m$ periodic torsions. For each of the $n$ receptor residues, we specify the position of its $C_\alpha$ atom and the orientation of a local backbone frame. We additionally track the $k$ defined side-chain torsions across the receptor. With $\mathbb T=\mathbb R/2\pi\mathbb Z$, the joint configuration space is
\begin{equation}
\mathcal M=\underbrace{\mathbb R^3\times\mathrm{SO}(3)\times\mathbb T^m}_{\mathrm{ligand}}
\times\underbrace{(\mathbb R^3\times\mathrm{SO}(3))^n\times\mathbb T^k}_{\mathrm{receptor}}.
\end{equation}
Its nominal dimension is $6+m+6n+k$. This count describes the variables passed to the structure integrator. The network may use a larger set of features to determine their updates. Rotations about selected bonds preserve the geometry of the rigid groups on either side. Independent residue frames permit backbone rearrangements but do not enforce continuity across every peptide bond.

\subsection{Riemannian diffusion bridges for molecular docking}
\label{sec:riemannian-diffusion-bridge-generative-models}
We pair an initial configuration $X_0$ with the experimentally determined complex $Y$. The receptor starts from the supplied structure or a perturbed training conformation. Random placement, orientation and torsions of the ligand introduce uncertainty about where and how it binds. A logarithmic bridge~\cite{jo2023mixture-of-riemannian-diffusion-processes} defines intermediate training configurations conditional on the endpoint.

For each factor $j$ of $\mathcal M$, let $\beta_j(t)$ denote the instantaneous noise variance and $A_j(t)=\int_t^1\beta_j(s)\,\mathrm ds$ the remaining variance. For $t<1$, the conditional drift is
\begin{equation}
b_j(x,t\mid y)=\frac{\beta_j(t)}{A_j(t)}\operatorname{Log}_{x}(y).
\label{eq:bridge_sde_generic}
\end{equation}
The logarithm gives a displacement for translations, a relative rotation vector for orientations and a wrapped angular difference for torsions. The factor-specific schedules accommodate the different scales of translational and angular motion. The directions of these updates depend on the joint configuration of the two molecules through a shared predictor. At inference, the predictor estimates the required updates from the current structure, molecular features and bridge time without access to $Y$. Time indexes the generation procedure and has no assigned kinetic interpretation.

\subsection{Equivariant architecture for molecular interaction modeling}
\label{sec:hierarchical-design}
\paragraph{Molecular graph.}
The graph comprises ligand atoms, receptor residues and receptor hubs. Ligand features encode chemical connectivity and stereochemistry through the molecular heat transformer~\cite{qiao2024neuralplexer}. Protein sequence features are associated with the corresponding residues. Residue frames and side-chain angles locate atoms within each residue. This representation allows the model to use local atomic geometry without assigning a separate persistent graph node to each protein atom. Receptor hubs provide a route for information exchange across spatially separated regions of the protein.

\paragraph{Interaction features.}
We encoded protein sequences with ESM~C~\cite{candido2026esmfold2} and combined the resulting residue embeddings with local structural features. An interaction network of 18 blocks applies intramolecular attention, bidirectional cross-attention and gated updates to features shared by each ligand atom and receptor residue. Each block uses 256 channels for individual atoms or residues, eight attention heads and 128 channels for atom--residue pairs. We computed these features once for each input complex. All candidates share them throughout sampling, while the structure network recomputes local distances and directions at each step.

\paragraph{Equivariant updates.}
We use E2Former-based attention~\cite{li2025e2former} to propagate scalar and higher-order features. Invariant contractions of queries and keys determine attention weights, with pair features contributing a bias to the attention scores. The network combines directional features in a common coordinate frame so that a global rotation of the input rotates the predicted displacement vectors accordingly. The scope of attention and the choice of tensor product for the value update are specified separately. This permits the use of Wigner-$6j$ recoupling on relations involving receptor hubs while retaining direct ligand--residue communication.

Separate readouts predict translations, rotations and torsional changes. To refine ligand orientation, we added a rotation correction derived from local atom--residue pairs. For each ligand atom, the model combines the shared pair features with the current distance, atom features and bridge time to weight the directions towards neighboring residues. Taking the cross product of each atom's displacement from the ligand centroid with its weighted direction yields an axial vector. We normalize the sum of these vectors by ligand size and spatial extent and add it to the ligand rotation in tangent space (Supplementary Section~S4).

\subsection{Training data and conformational augmentation}
\label{sec:training-data-sources}\label{sec:apo-perturbation}
We constructed training examples from 90,087 eligible Protein Data Bank entries processed with the K-Fold assembly pipeline. Each example pairs the bound coordinates with an initial receptor structure and a molecular graph for each ligand. We established correspondence between the starting and bound structures before assigning geometric targets. Where several ligands occur in the same assembly, each ligand has its own rigid transformation and internal torsions, and all ligands share the receptor configuration.

We used RieProDy to vary the starting conformation of the receptor during training. Perturbations in internal coordinates propagate through the covalent structure, producing correlated displacements of atoms within a residue and across adjoining residues. We converted the perturbed coordinates into residue frames and side-chain angles while retaining the experimental complex as the endpoint. Varying the starting conformation in this way exposes the model to different initial errors for the same bound structure. The amplitude of this perturbation and the noise added along the bridge are separate training parameters.

\subsection{Training objectives and optimization}
We sampled a bridge time and constructed an intermediate complex for each training pair. We supervised ligand and receptor motions separately, masking undefined torsions. For a predicted tangent vector $u_{\theta,j}$, the squared-error form of the bridge regression objective is
\begin{equation}
\mathcal L_{\mathrm{bridge}}=\mathbb E\left[\sum_j w_j(t)\left\|u_{\theta,j}(X_t,t)-b_j(X_t^j,t\mid Y^j)\right\|_j^2\right].
\label{eq:bridge_objective}
\end{equation}
Here $w_j$ accounts for the relative scale of each term and the norm is evaluated in the tangent space of the corresponding factor. We supervised intermolecular distances, atomic endpoints and confidence. Additional ligand supervision combined a mean squared pose error with a smooth local distance agreement loss.

\paragraph{Two-stage training.}
In Stage~1, we trained Rifit for 31,000 optimizer updates with crops of 256 or 384 residues. In Stage~2, we increased the crop sizes to 384 and 512 residues and introduced the local rotation correction with an initially zero output. We continued training from the Stage~1 weights and optimizer state. We used the exponential moving average of the weights after 4,000 additional updates, for a cumulative total of 35,000. Each update in both stages used 96 examples with three bridge draws per example. Supplementary Section~S7 describes optimization and Section~S16 describes the training ablations.

\subsection{Structure generation and candidate ranking}
\label{sec:inference}
For each system and seed, we generated five candidates. We added translations, composed rotations and wrapped torsions, updating the receptor and ligand from the same intermediate structure. We used 20 deterministic refinement steps for the main comparison and eight for Rifit Fast. Both settings used the same weights. We selected the candidate with the highest unrounded predicted complex confidence (pcLDDT) within each seed, breaking ties by the lowest candidate index. We retained its paired receptor and ligand for all metrics. In the sampling ablation we also tested stochastic ligand updates followed by a final deterministic step, keeping the receptor updates deterministic.

\subsection{Benchmark datasets and input preparation}
We evaluated 130 complexes from PoseBusters~\cite{ma2024posebench,buttenschoen2024posebusters}. For RNP~\cite{skrinjar2026rnp}, we applied the same 14 exclusions from the original 682 inputs to all methods, including 12 technical exclusions identified after inspecting predictions (Supplementary Section~S9). Results on both benchmarks informed model and sampler selection. We therefore report retrospective performance.

For Rifit we used protein-only AlphaFold~3 assemblies on PoseBusters and template-free AlphaFold2 predictions~\cite{jumper2021alphafold2} on RNP, reusing receptor structures for identical sequences. We reconciled ligand connectivity and stereochemical assignments with the reference and removed bound coordinates before generating input conformers. We supplied no binding-site coordinates.

\subsection{Baseline methods}
We rescored unrelaxed public PoseBench predictions on PoseBusters. For RNP, we ran DiffDock-L, DynamicBind, NeuralPLexer and FlowDock~\cite{corso2022diffdock,lu2024dynamicbind,qiao2024neuralplexer,morehead2025flowdock} with the same template-free receptor inputs and used released predictions for AlphaFold~3, Chai-1, Boltz-1 and Protenix. K-Fold used AtlasFold initialization on both panels. Each method ranked its own candidates before structural evaluation. Supplementary Section~S10 details the input formats, ranking rules and sources of structural scores.

\subsection{Structural evaluation}
\label{sec:metrics}
We defined pose recovery as a symmetry-corrected ligand heavy-atom RMSD below 2~\AA{} after receptor alignment. For PoseBusters we enumerated equivalent binding sites in the reference assembly. At each admissible site we aligned corresponding receptor heavy atoms within 10~\AA{} of the reference ligand and applied the transformation to the predicted ligand. We retained the lowest RMSD over eligible correspondences without independently fitting the ligand. All methods used the same list of admissible sites. For RNP we used OpenStructure scores (Supplementary Sections~S10 and S11).

Joint success required that the same top-ranked pose also preserve ligand chemical identity. We checked the molecular graph, connectivity inferred from three-dimensional coordinates and stereochemistry specified by the query (Supplementary Section~S12). For each repeat we divided the number of successes by the full panel size, counting missing or unscorable predictions as failures. We report the mean and sample standard deviation across three repeats on PoseBusters and five on RNP where available. For the ablations we used RMSD alone and three inference seeds on each panel. Oracle@5 counts a system as recovered if any of the five candidates within a seed meets the RMSD threshold.

\subsection{Computational performance}
We timed generation, confidence estimation and output for five candidates per target on NVIDIA GH200 GPUs in runs separate from accuracy evaluation. We divided elapsed GPU time by the number of completed targets. For throughput comparisons, Rifit used batches of up to 32 targets from prepared graphs and other methods processed one target at a time. For the protein length analysis all methods used one target per batch. We estimated training cost from device hours scaled by peak arithmetic throughput relative to an A100. Supplementary Section~S14 specifies timing boundaries, extrapolations and separate implementation tests.

For library screening we used one predicted KRAS G12D structure and eight refinement steps per ligand. We divided total allocated GPU seconds, including interrupted runs and recovery, by the number of ligands with an archived pose (Supplementary Section~S15).
\par\endgroup

\backmatter
\makeatletter
\def\toclevel@subparagraph{1}
\makeatother

\bmhead{Supplementary information}

See the accompanying Supplementary Information.

\bmhead{Data availability}

The preprocessed data used to train Rifit are available in the \href{https://github.com/mseok/RDBDock}{Rifit repository on GitHub}.

\bmhead{Code availability}

The code for training Rifit, sampling complexes, and evaluating the
generated structures is available in the \href{https://github.com/mseok/RDBDock.git}{Rifit repository on GitHub}.

\bmhead{Acknowledgements}

This work was supported by grants to Hyeongwoo Kim, Seokhyun Moon and Woo Youn Kim through the Basic Science Research Programs of the National Research Foundation of Korea, funded by the Ministry of Science and ICT (RS-2023-NR077040 and NRF-2022M3J6A1063021).

\bmhead{Author contributions}

Hyeongwoo Kim developed the methodology and conducted the experiments.
Woo Youn Kim supervised the project.
All authors contributed to writing the manuscript.

\bmhead{Competing interests}

The authors declare no competing interests.

\bibliography{sn-bibliography}

\end{document}